\documentclass[11pt]{article}
\pdfoutput=1

\usepackage[margin=1in]{geometry}
\usepackage{amsmath,amssymb}
\usepackage{booktabs}
\usepackage{graphicx}
\usepackage{listings}
\usepackage{xcolor}
\usepackage{tikz}
\usetikzlibrary{positioning, arrows.meta, fit, backgrounds, calc}
\usepackage[hidelinks]{hyperref}

\newcommand{\code}[1]{\texttt{\small #1}}

\title{Zero-copy interoperability between PETSc device sparse operators\\
and PyTorch autograd}
\author{Mark F. Adams\\
\small Lawrence Berkeley National Laboratory\\
\small \texttt{mfadams@lbl.gov}}
\date{}

\begin{document}
\maketitle

\begin{abstract}
Unstructured sparsity is central to both scientific computing and a growing
class of deep-learning models, but the two ecosystems keep their sparse
operators separate. We describe a bridge that exposes a PETSc device sparse
matrix as a differentiable PyTorch operator: the matrix never leaves PETSc;
only the operands cross, as DLPack pointers, in both passes. On
an NVIDIA A100, on the block sparsity pattern of a three-dimensional $Q_2$
elasticity operator, the bridged operator matches PETSc called directly, and
PETSc's native block class beats \code{torch.sparse} at the block sizes
typical of vector-valued PDE discretizations --- $3.5\times$ over torch's
BSR format and $1.4\times$ over its CSR at block size 3 --- though not
everywhere: torch's CSR kernel wins once batches are wide ($2.2\times$ at 64
right-hand sides), and part of the bridge's value is making whichever kernel
is faster reachable from the same model code. The bridge itself is free only
after the wrapper objects at the boundary are cached; their construction is
a fixed per-call cost that dominates below roughly $10^{4}$ unknowns.
The construction extends to trainable nonzero values, batched right-hand
sides, and distributed operators, where caching must respect collective
PETSc object creation: pooled wrappers are repointed by rank-local pointer
swaps, and the bridged product tracks raw PETSc within a fixed few
microseconds per call on eight GPUs across two nodes. Correctness gates,
stream-ordering semantics, and cost measurements support each claim.
\end{abstract}

\section{Motivation}

Exploiting sparsity is becoming important in optimizing deep-learning models:
pruning, mixtures of experts, attention with structured masks, and graph
networks all produce operators that are sparse but not regularly so. Scientific computing has exploited unstructured
sparsity for decades, and its libraries have accumulated the machinery that
pays off there: blocked storage formats, vendor kernel dispatch, coarsening
and aggregation algorithms. The two bodies of work are largely disjoint in
practice, and the boundary between them is typically crossed by copying
arrays (the standard interchange route is a host-side NumPy export),
though not always: JetSCI~\cite{jetsci} moves assembled matrix values from
JAX into PETSc on the device, without a host round trip.

This paper describes software that removes the copy for one operation: applying a
sparse matrix and its transpose inside a PyTorch~\cite{pytorch} autograd
graph. The matrix is a PETSc~\cite{petsc-web-page} \code{Mat} living on the GPU;
the vectors are PyTorch tensors living on the same GPU; the handoff is
DLPack~\cite{dlpack}. What makes the exercise worth writing down is not the
plumbing (petsc4py has exported DLPack since 2021, added by Zhang in the
course of driving PETSc's adjoint time integrators from PyTorch~\cite{pnode})
but what the measurements show about where such a bridge actually spends its
time.

The uses this construction serves are those where a fixed sparse operator sits
inside a loss and gradients are needed with respect to the vectors it acts on. A
physics-informed loss can evaluate its residual through the same assembled
operator the production solver uses, rather than a PyTorch re-implementation of
it. An unrolled iteration $x \leftarrow x + M_\theta(b - Ax)$ can train a
learned correction $M_\theta$ against a real operator, including a Galerkin
coarse operator taken from a GAMG hierarchy, an object only the multigrid
library can produce. And an inverse problem can recover $x$ from observations of
$Ax$ by gradient descent; the training loop of \S\ref{sec:performance} is one.
In all three, gradients flow to the vectors the operator acts on.
\S\ref{sec:trainable} extends the construction to the operator itself: the
stored nonzeros become trainable over a fixed sparsity pattern, which is the
shape of learning a sparse operator or preconditioner with a prescribed
stencil.

Our contributions are:
\begin{enumerate}
  \item a differentiable PyTorch operator backed by a PETSc device \code{Mat}
    --- vector operands aliased rather than copied, in both directions and
    both passes --- extended to trainable nonzero values over a fixed
    sparsity pattern, to batched right-hand sides, and to distributed (MPI)
    operators (\S\ref{sec:design}, \S\ref{sec:trainable}--\S\ref{sec:mpi});
  \item a measurement of where the cost of such a bridge actually lies: not
    in data movement, which DLPack has solved, but in per-call object
    construction at the boundary --- the wrapper objects must be cached
    (\S\ref{sec:performance}), and under MPI, where every rank must enter an
    object creation together, the cached wrappers must be repointed by a
    local pointer swap rather than re-created whenever one rank's cache
    misses (\S\ref{sec:mpi});
  \item correctness gates on the GPU, including the observation that PETSc's
    device transposed product is not bit-reproducible run to run, which
    constrains what a gate can assert (\S\ref{sec:correctness}).
\end{enumerate}

\paragraph{Related work.} The direction taken here is to leave the matrix in
PETSc and apply it inside the autograd graph, so that vectors cross the
boundary on every call. JetSCI~\cite{jetsci}, concurrent work coupling JAX to
PETSc, sends traffic the other way across the same boundary: it differentiates
element-level residuals and Jacobians in JAX and hands the assembled global
sparse system to PETSc for the Krylov solve, so what crosses is matrix values,
on the device, via DLPack and CuPy, and PETSc stays outside the autograd graph
entirely. That work also reports testing a \code{MATSHELL} whose product calls
back into JAX and abandoning it, because the cost of crossing the boundary on
every solver iteration overwhelmed the benefit. That cost is not the one we
measure, since their callback also evaluates the operator in JAX where ours
dispatches to a compiled PETSc kernel, but it has a component in common; in
our setting, \S\ref{sec:performance} locates that component in per-call
wrapper construction rather than in the data path, and shows it can be
cached out of the hot path entirely.

Closer to the construction here, \code{torch-sla}~\cite{torchsla} exposes sparse
solvers (direct, iterative, nonlinear and eigenvalue) to PyTorch
behind one autograd-aware interface, wrapping five backends in
\code{torch.autograd.Function} with the forward calling the backend and the
backward running an adjoint solve. It makes the same observation we rely on,
that \code{torch.sparse} offers low-level kernels and little else, and it
names PETSc, Trilinos, hypre and AmgX as backends its abstraction is
designed to admit but does not yet wrap. The object differs, a solve there and a single
operator application here, but the wrapping pattern is the same one, and
\S\ref{sec:performance} reports what the wrapping itself costs per call.

\section{Design}
\label{sec:design}

\paragraph{What crosses.} The matrix stays a PETSc \code{Mat} for its entire
life. On a CUDA build it is either \code{MATSEQAIJCUSPARSE}, which dispatches to
cuSPARSE~\cite{cusparse}, or \code{MATSEQBAIJCUDA}, a native block-sparse extension developed
in our PETSc fork~\cite{adamsbaij}. Only the vectors cross the language
boundary: the matrix is the object with structure, setup cost, and
format-specific kernels, and there is no reason to teach PyTorch about any of
it.

\paragraph{The autograd rule.} For a linear map $y = Ax$ the vector-Jacobian
product is $\bar{x} = A^{T}\bar{y}$, so the entire differentiable operator is
one product forward and one transposed product backward:

\begin{lstlisting}
class _PETScMatMul(torch.autograd.Function):
    @staticmethod
    def forward(ctx, x, op):
        ctx.op = op
        return op.apply(x, transpose=False)   # A.mult

    @staticmethod
    def backward(ctx, grad_y):
        return ctx.op.apply(grad_y.contiguous(), transpose=True), None
\end{lstlisting}

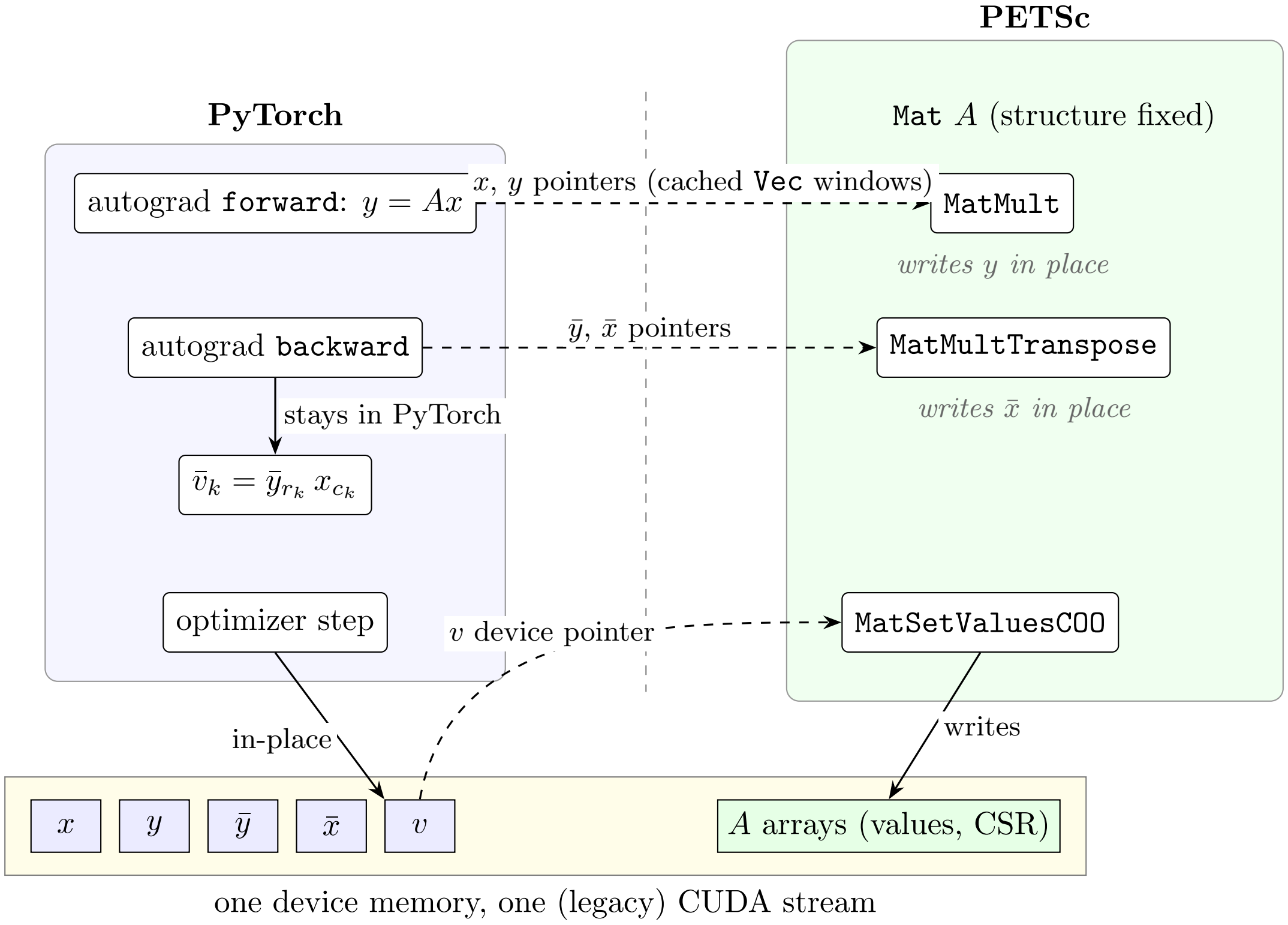
\begin{figure}[t]
\centering
\begin{tikzpicture}[
  font=\small,
  op/.style={draw, rounded corners=2pt, fill=white, inner sep=4pt, minimum height=1.7em},
  tbuf/.style={draw, fill=blue!8, inner sep=3pt, minimum height=1.5em, minimum width=2.0em},
  pbuf/.style={draw, fill=green!10, inner sep=3pt, minimum height=1.5em, minimum width=2.0em},
  ptr/.style={-{Stealth}, dashed, semithick},
  dat/.style={-{Stealth}, semithick},
  note/.style={font=\footnotesize\itshape, text=black!60},
  albl/.style={font=\footnotesize, fill=white, inner sep=1.5pt},
]
\node[op]                         (fwd) {autograd \code{forward}: $y = Ax$};
\node[op, below=2.4em of fwd]     (bwd) {autograd \code{backward}};
\node[op, below=2.2em of bwd]     (gat) {$\bar v_k = \bar y_{r_k}\, x_{c_k}$};
\node[op, below=2.2em of gat]     (opt) {optimizer step};
\node[op, right=13em of fwd]      (mul) {\code{MatMult}};
\node[op, right=13em of bwd]      (mlt) {\code{MatMultTranspose}};
\node[op, right=13em of opt]      (upd) {\code{MatSetValuesCOO}};
\node[font=\small] at ($(mul.north)+(1.5em,1.6em)$) (matlbl) {\code{Mat} $A$ (structure fixed)};
\begin{scope}[on background layer]
\node[draw=black!50, rounded corners=4pt, fill=black!4, fit=(mul)(mlt)(upd)(matlbl),
      inner xsep=8pt, inner ysep=6pt] (mat) {};
\end{scope}
\begin{scope}[on background layer]
\node[draw=black!40, rounded corners=4pt, fill=blue!4, fit=(fwd)(bwd)(gat)(opt),
      inner sep=9pt, label={[font=\small\bfseries]above:PyTorch}] (dom1) {};
\node[draw=black!40, rounded corners=4pt, fill=green!6, fit=(mat),
      inner sep=9pt, label={[font=\small\bfseries]above:PETSc}] (dom2) {};
\end{scope}
\node[tbuf, below=4.2em of opt, xshift=-6em] (bx)  {$x$};
\node[tbuf, right=0.5em of bx]  (by)  {$y$};
\node[tbuf, right=0.5em of by]  (bgy) {$\bar y$};
\node[tbuf, right=0.5em of bgy] (bgx) {$\bar x$};
\node[tbuf, right=0.5em of bgx] (bv)  {$v$};
\node[pbuf, right=7.5em of bv, minimum width=9.5em] (bA) {$A$ arrays (values, CSR)};
\begin{scope}[on background layer]
\node[draw=black!50, fill=yellow!10, fit=(bx)(bA), inner xsep=8pt, inner ysep=7pt,
      label={[font=\small]below:{one device memory, one (legacy) CUDA stream}}] (band) {};
\end{scope}
\draw[dash pattern=on 3pt off 3pt, black!50]
  ($(dom1.north east)!0.5!(dom2.north west)$) -- ($(dom1.south east)!0.5!(dom2.south west)$);
\draw[ptr] (fwd) -- node[albl, above] {$x$, $y$ pointers (cached \code{Vec} windows)} (mul);
\draw[ptr] (bwd) -- node[albl, above] {$\bar y$, $\bar x$ pointers} (mlt);
\draw[ptr] (bv.north) to[out=80, in=180]
  node[albl, above, pos=0.45] {$v$ device pointer} (upd.west);
\draw[dat] (bwd) -- node[albl, right=1pt] {stays in PyTorch} (gat);
\draw[dat] (opt.south) -- node[albl, left=1pt, pos=0.6] {in-place} (bv.north west);
\draw[dat] (upd.south) -- node[albl, right=1pt, pos=0.5] {writes} (bA.north);
\node[note, anchor=north] at ([yshift=-0.2em]mul.south) {writes $y$ in place};
\node[note, anchor=north] at ([yshift=-0.2em]mlt.south) {writes $\bar x$ in place};
\end{tikzpicture}
\caption{The components of the bridge and the traffic between the domains.
Solid arrows move or compute data on one side;
dashed arrows are the only traffic across the boundary, and each carries a
device pointer, never data. Buffer colors follow the owning domain: every
vector, including the kernel outputs $y$ and $\bar x$, is PyTorch-owned; the
matrix arrays are PETSc-owned. The value gradient $\bar v$ never enters
PETSc; the value update of \S\ref{sec:trainable} is the one write into
PETSc-owned memory, and the matrix structure never leaves it.}
\label{fig:arch}
\end{figure}

\paragraph{How the operands cross.} Both operands are wrapped with
\code{PETSc.Vec().createWithDLPack(t)}, which consumes the tensor's DLPack
export and calls \code{VecCreateSeqCUDAWithArray} on the device pointer it
carries. Two details matter. First, the input tensor must be detached before
it is exported: PyTorch raises an error on DLPack export of a tensor that
requires grad, and rightly so here --- the gradient is supplied explicitly by
\code{backward}, so the kernel must not be
graph-tracked. Second, the output is not produced by PETSc and then copied into
a tensor. PyTorch allocates it as \code{x.new\_empty(m)}, wrapped the same way
and passed to \code{MatMult} as the destination, so the kernel writes
directly into PyTorch-owned memory. PyTorch owns both buffers, so there is no
lifetime hazard and no clone on either side. A correctness gate (a test
that must pass before any result in this paper is reported) checks the
aliasing rather than assuming it: the \code{Vec}'s device pointer is
bit-identical to the tensor's \code{data\_ptr()}, in both directions.

Figure~\ref{fig:arch} shows the components of the bridge and the traffic
between the two domains. Every arrow that crosses the
domain boundary carries a pointer; no data does. The vector buffers, including
the outputs the kernels write, are PyTorch-owned; the matrix arrays are
PETSc-owned, and the value update of \S\ref{sec:trainable} is the one place
PyTorch-held data enters those arrays.

\section{Stream ordering}
\label{sec:streams}

DLPack carries a stream handle, but petsc4py calls \code{\_\_dlpack\_\_()} with
no stream argument, so PyTorch performs no producer-side synchronization when
exporting the buffer. Ordering is therefore the consumer's responsibility, and
getting it wrong yields wrong answers rather than errors.

The relevant fact is that PETSc launches its CUDA work on
\code{PetscDefaultCudaStream}, which is initialized to \code{NULL}, the
legacy default stream, and PyTorch's default stream for a device is also that
legacy stream. On the common path, the two libraries are already ordered by the
stream itself, and no synchronization is needed.

The case that needs work is a caller inside a \code{torch.cuda.stream(...)}
block. PyTorch creates those side streams non-blocking, so they are not
implicitly ordered against the legacy stream: a kernel PyTorch queued on the
side stream may not have run when PETSc reads the buffer. We close this with a
pair of CUDA events instead of a device synchronize: one makes PETSc's stream
wait on the caller's before the product, the other makes the caller's stream
wait on PETSc's after. An event-wait is the lighter tool: it orders the two
streams against each other, on the device, without stopping the host or any
other stream, where a device synchronize stalls everything until the whole
device drains. Since PyTorch's default stream is a handle on the same legacy
stream PETSc uses, both waits are expressible in the PyTorch API alone. If a
PyTorch build ever moves its default stream off the legacy stream, the handle no
longer refers to PETSc's stream and the bridge falls back to a full device
synchronize.

The implementation carries all three policies (CUDA events, full synchronize,
and none) because the first version of the event code was slower than the
synchronization it was replacing. PyTorch's \code{current\_stream()} and
\code{default\_stream()} accessors cost about $4.6\,\mu$s each from Python;
calling four of them per product cost more than the two device synchronizes they
were meant to avoid. Since the stream PETSc launches on is a fixed property of
the process, we resolve it once and cache it, with one ordering decision per
product.

\section{Correctness}
\label{sec:correctness}

The apply path is gated by 19 device tests, run for both matrix classes, and in
every combination of synchronization policy (event and full) and wrapper-cache
setting; 9 further tests cover the host path, and the trainable extension
carries its own gates (\S\ref{sec:trainable}). The substantive ones here are:

\begin{itemize}
  \item \textbf{Autograd.} \code{torch.autograd.gradcheck} passes in double
    precision on the GPU, for the scalar operator and for a block operator
    with genuine $3\times3$ elasticity blocks (the assembled beam operator of
    \S\ref{sec:performance}). A module-level check confirms
    $\partial\|Ax\|^{2}/\partial x = 2A^{T}Ax$ through the device kernel.
  \item \textbf{Kernel parity.} The forward pass bit-matches a product computed
    entirely inside PETSc, with PETSc's own vectors and no DLPack involved.
  \item \textbf{Zero copy.} Pointer identity as described above; the result
    appears in the pre-existing output tensor without reallocating it; and a
    loop of 50 products allocates no device memory beyond the outputs.
  \item \textbf{Stream ordering.} A product whose input is produced by a kernel
    queued on a non-default stream returns the same answer as the reference.
\end{itemize}

One gate could not be written as intended. We required the backward pass to
bit-match \code{MatMultTranspose}, as the forward pass does, but it fails,
because PETSc's own transposed product is not bit-reproducible on the
device. Two pure-PETSc calls on identical input differ by about one ulp
($3.6\times10^{-15}$ absolute against values of scale 16.5 on the assembled
beam operator), the transposed product being accumulated with
atomics whose order varies between launches. The reason is structural: a
transposed product scatters each block's contribution into an output segment
that other block rows also write, so it must accumulate atomically across rows.
The forward product confines its accumulation to one row's output segment, and
was bit-reproducible in every case we measured. The gate is therefore bit-equality in the
forward direction and $10^{-14}$ relative tolerance in the transposed direction,
which is what the underlying kernel can promise. This is a property of the
kernel, not of the bridge, but it is exactly the kind of thing an autograd
wrapper hides unless checked.

\section{Performance}
\label{sec:performance}

\paragraph{Setup.} All measurements are on one NVIDIA A100-SXM4-40GB (CUDA 12.9)
in double precision, with PyTorch 2.11 and a fork of PETSc (forked from
release 3.25.4) built with
\code{--with-cuda --with-mpi=0}; \S\ref{sec:mpi} runs the same node type, so
every number in the paper comes from one machine. The test operator is the
block sparsity pattern of a three-dimensional $Q_2$ hexahedral elasticity
discretization, PETSc's \code{snes/tutorials/ex56} cantilever beam, with
$b$ unknowns per mesh node: 61--62 block columns per block row at one
million unknowns, the family that multi-field discretizations on one mesh
produce ($b=1$ scalar diffusion, $b=3$ elasticity). The block size is a
benchmark parameter, swept over $b \in \{1,2,3,4,6,8\}$ with one mesh per
block size holding the total near one million unknowns (0.92--1.04M), and
for each block size every path applies the same matrix, stored as
$b\times b$ blocks for the block paths and expanded to scalar CSR for the
CSR paths.

Two operator sources feed the paper, and which result uses which is part of
the claim. The throughput tables use this verified pattern instantiated with
synthetic, diagonally dominant values: they are \emph{not} assembled
Jacobians --- nothing a throughput measurement produces depends on the
values --- and the license for that is measured rather than assumed. The
assembled \code{ex56} elasticity operator on the same mesh (real
finite-element values, identical pattern) runs within $0.31\%$ of the
generated $b=3$ operator on the block class and $0.71\%$ on the CSR class,
and the assembled scalar
Laplacian (\code{ex56 -run\_type 2}, a different boundary elimination) lands
within $0.21\%$ of the generated $b=1$ point in throughput. Everything that
carries a gradient or a loss trajectory (the training loop below, and the
gates of \S\ref{sec:correctness} and \S\ref{sec:trainable}) uses real
assembled elasticity operators, never synthetic values.
Degree-of-freedom order is part of the setup, because SpMV is gather-bound:
generated operators are numbered lexicographically along the mesh lattice,
and every assembled dump is bandwidth-reordered
(\code{-dm\_reorder\_section\_type rcm}), which lands in the same locality
class. DMPlex's raw ordering (scattered like a random permutation)
costs the block class $5.3\%$ and the CSR class nothing, moving the
cuSPARSE/BAIJCUDA ratio at block size 3 from 1.35 to 1.27, so the ratios
here are quoted with their ordering (and, after \S\ref{sec:mpi}, their GPU
count) attached.

Every path multiplies the same matrix by the same vector and is checked before
timing (the paths agree to roundoff error). Timings are the best of two
sweeps of 300 calls each, after a one-second warm-up; each sweep is an
average over its calls, and we take the better sweep rather than the mean of
both because timing interference is one-sided --- an OS or clock event can
only slow a sweep down, never speed it up, so the better sweep is the better
estimate of the undisturbed rate. The warm-up must be
timed rather than counted: an idle A100 runs the first several hundred calls of
a heavy kernel about 25\% slow while its clocks ramp, enough to manufacture a
difference between two paths running the identical kernel.

\begin{figure}[t]
\centering
\includegraphics[width=\textwidth]{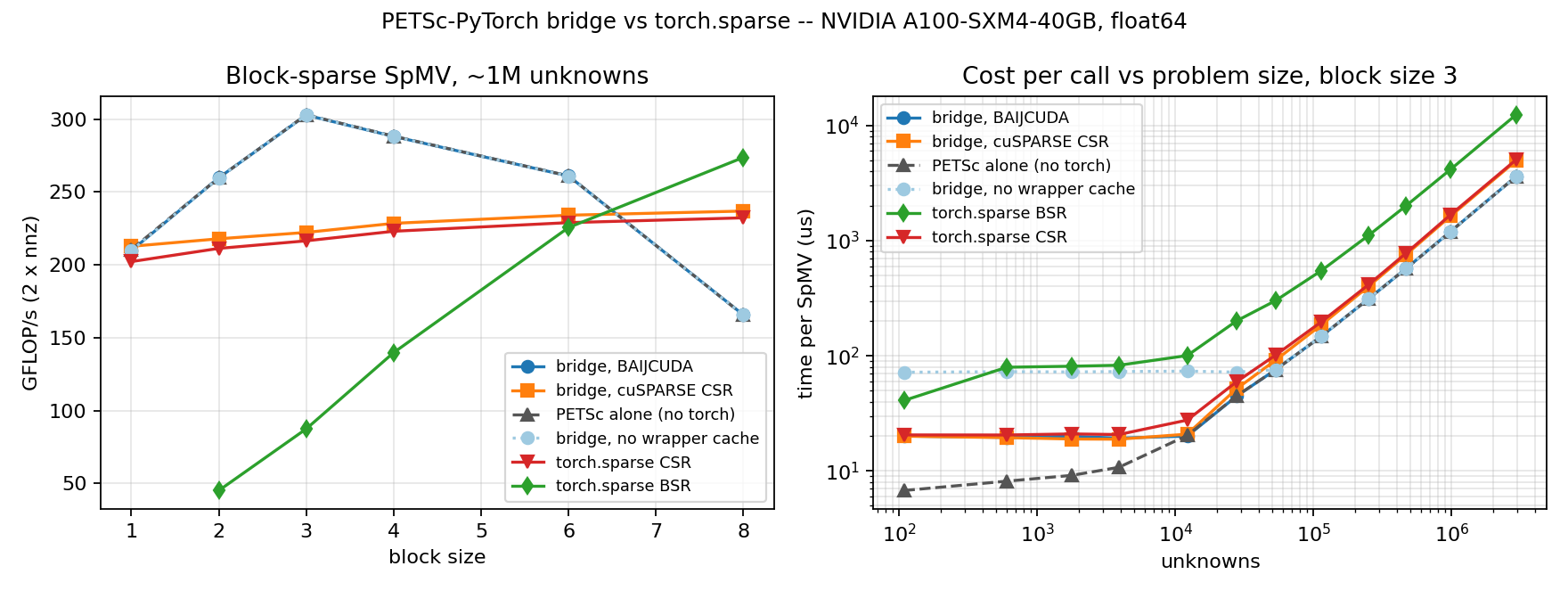}
\caption{Left: throughput against block size at approximately one million
unknowns. Right: cost per product against problem size at block size 3, on a
mesh ladder reaching from 108 to 2.9 million unknowns; the uncached bridge
carries a fixed wrapper-construction cost that dominates below roughly
$10^{4}$ unknowns, while the cached bridge tracks PETSc called directly.}
\label{fig:bench}
\end{figure}

\paragraph{The bridge is free; constructing wrappers is not.} The bridged
operator and PETSc called directly run at the same speed, within measurement
noise, at every block size (Table~\ref{tab:main};
the two lines lie on top of each other in the left panel of
Figure~\ref{fig:bench}), and at every rung of a mesh ladder from 108 to
2.9 million unknowns the gap above $10^{4}$ unknowns is under one
microsecond (right panel of Figure~\ref{fig:bench}).

Building the wrappers per call rather than caching them adds a flat
$\approx52$--$54\,\mu$s per product (two \code{createWithDLPack}
constructions and destructions, about $26\,\mu$s per operand), and whether
that matters is purely a question of kernel length. At one million unknowns
this operator's product runs $1.2\,$ms, and the \code{no wrapper cache} row
of Table~\ref{tab:main} is indistinguishable from the cached bridge at every
block size: the construction hides completely under the kernel. On a
sparser operator whose product took tens of microseconds this row carried
the section's lesson; its flatness here is itself a measurement, and the
lesson now lives at the small end of the size ladder. Below about $10^{4}$
unknowns the cached bridge runs at a flat $\approx20\,\mu$s floor against
PETSc's own $6.8$--$20.4\,\mu$s, the uncached bridge adds its
$\approx53\,\mu$s on top of that, and both costs vanish into the kernel as
it grows past them (the uncached penalty is $+53.5\,\mu$s at
$1.2\times10^{4}$ unknowns, $+27.4$ at $2.8\times10^{4}$, and $+0.2$ from
$5.3\times10^{4}$ on).

The gap between the cached bridge and PETSc alone at the small end
($13.3\,\mu$s at 108 unknowns, $8.5$ at 3{,}888) is Python: the autograd
machinery, shape checks, and output allocation, a fixed per-product cost
that has disappeared by $1.2\times10^{4}$ unknowns. One boundary cost
behaves differently, and the difference is worth stating: wrapper
construction and the Python overhead are CPU-side costs that hide under any
sufficiently long kernel, but a full device synchronize serializes the
device and never hides. Choosing the event handshake of \S\ref{sec:streams}
over a synchronize therefore saves a flat $22$--$27\,\mu$s at every size
above $10^{4}$ unknowns ($1222.4$ versus $1198.0\,\mu$s at block size 3,
one million unknowns).

A wrapper is simply a window onto a (pointer, length) pair, so it
can be reused whenever a tensor presents the same pair. PyTorch's caching
allocator hands back the same addresses call after call, so a cache of a few
entries hits on essentially every iteration of a training loop. Reuse is safe
because \code{createWithDLPack} invokes the DLPack manager's deleter as it
returns: the \code{Vec} holds no reference to the tensor, cannot keep a freed
block alive, and is only handed back for a tensor that currently has that
address and length. A gate confirms that a reused wrapper observes writes
PyTorch makes to the buffer.

\paragraph{Against \code{torch.sparse}.} At the small block sizes typical of
vector-valued PDE discretizations, the bridged PETSc operators are faster than
PyTorch's own sparse formats~\cite{torchsparse}. At block size 3
(elasticity, the physically meaningful point on this mesh) the bridged
block class is $3.5\times$ faster than \code{torch.sparse} BSR ($1198.0$
versus $4149.7\,\mu$s) and $1.4\times$ faster than \code{torch.sparse} CSR
($1198.0$ versus $1675.6\,\mu$s); the bridged cuSPARSE class and torch's CSR
dispatch to the same vendor library and land within $3\%$ of each other, so
the advantage belongs to the block format, not to the bridge.
\code{torch.sparse} BSR fails outright at $b=1$ with an internal assertion,
where PETSc's block class dispatches to a scalar kernel instead.

The advantage is not uniform, and its boundary is a kernel-coverage fact
rather than a format fact. PyTorch's BSR kernel scales better with block
size than PETSc's block kernels on this operator: the gap narrows from
$3.5\times$ at $b=3$ to $1.16\times$ at $b=6$, and at $b=8$
\code{torch.sparse} BSR is the fastest path measured ($3283.4\,\mu$s against
$3794.0$ for cuSPARSE and $5426.6$ for BAIJCUDA). The inversion has an exact
cause: PETSc's fast block kernels are templated on the block size at compile
time --- that is what keeps their accumulators in registers --- and are
instantiated only up to block size 6, so the $b=8$ column falls through to
an older atomic kernel. That column is a statement about PETSc's kernel
coverage, not about block formats. The
cuSPARSE/BAIJCUDA ratio itself peaks at the elasticity point, $1.36$ at
$b=3$ --- on one GPU: under strong scaling the format-independent halo
exchange dilutes the block kernel's advantage, to $1.09$ on eight GPUs at
this size (\S\ref{sec:mpi}).

\paragraph{In a real loop.} Microbenchmarks repeat one call on one buffer, the
friendliest case for a cache keyed on addresses. As a check, we solve for $x$ in
$Ax = b$ on the real assembled beam at 3{,}888 unknowns with 400
Adam\footnote{Adam~\cite{adam}
is the stochastic gradient method most commonly used to train neural networks;
it scales each parameter's step by running estimates of the first and second
moments of its gradient.} steps whose loss is evaluated
through the bridge, so every step runs a forward and transposed product with
tensors the optimizer is modifying. The loss falls from $2.4$ to
$2.9\times10^{-5}$, and the wrapper cache achieves 1594 hits versus 8 misses,
99.5\% with a capacity of eight entries. PyTorch's allocator recycles addresses
tightly enough that a small cache survives contact with an optimizer. One
property of the trajectory deserves its own sentence: the loss falls five
orders of magnitude while $x$ is recovered only to $18\%$ relative error ---
on an ill-conditioned elasticity operator, a falling residual loss does not
mean the vector was recovered.

\begin{table}[t]
\centering
\caption{Time per product ($\mu$s) at approximately one million unknowns
(0.92--1.04M; one mesh per block size), A100, double precision. Lower is
better. For each block size every path applies the same matrix, stored as
$b\times b$ blocks or expanded to scalar CSR. $^{\dagger}$PETSc's fast
block kernels are templated on the block size at compile time and
instantiated only up to 6, so the $b=8$ column falls back to an older
atomic kernel ($b=1$ dispatches to the shuffle-based kernel).
\code{torch.sparse} BSR raises an internal assertion at block size 1.}
\label{tab:main}
\begin{tabular}{lrrrrrr}
\toprule
& \multicolumn{6}{c}{block size} \\
\cmidrule(l){2-7}
path & 1 & 2 & 3 & 4 & 6 & 8$^{\dagger}$ \\
\midrule
PETSc alone (no PyTorch)      &   577.1 &   939.5 &  1197.3 &  1775.5 &  2614.7 &  5429.4 \\
bridge, BAIJCUDA              &   579.2 &   939.4 &  1198.0 &  1776.5 &  2615.6 &  5426.6 \\
bridge, cuSPARSE CSR          &   571.0 &  1119.9 &  1632.1 &  2240.5 &  2916.4 &  3794.0 \\
bridge, no wrapper cache      &   579.2 &   939.6 &  1197.9 &  1776.5 &  2616.6 &  5428.2 \\
\code{torch.sparse} BSR       &     --- &  5411.5 &  4149.7 &  3663.1 &  3025.9 &  3283.4 \\
\code{torch.sparse} CSR       &   600.7 &  1154.9 &  1675.6 &  2295.1 &  2981.3 &  3869.8 \\
\bottomrule
\end{tabular}
\end{table}

\section{Trainable matrix values}
\label{sec:trainable}

Everything above holds $A$ fixed. The extension that makes the operator itself
trainable is small, because the two directions decompose cleanly: adding new
values to the matrix is a PETSc problem, differentiating with respect to them
is a PyTorch problem, and neither needs the other's machinery.

\paragraph{Forward.} The sparsity pattern is fixed at construction through
PETSc's coordinate interface (\code{MatSetPreallocationCOO}), and the nonzero
values live in a \code{torch.nn.Parameter}: a flat vector of length nnz for
the scalar classes, or dense $b_r\times b_c$ blocks for the block classes,
which accept block-indexed coordinates in our fork~\cite{adamsbaij}. Each
forward pass adds the values to the \code{Mat} with \code{MatSetValuesCOO}
(the $v$ arrow of Figure~\ref{fig:arch}) and runs \code{MatMult} as before. The update is skipped when the parameter is
unchanged since the last one, keyed on the tensor's in-place version counter,
so an inference loop pays nothing and a training loop pays one update per
optimizer step.

\paragraph{Backward.} Write $A=\sum_k v_k\, e_{r_k} e_{c_k}^{T}$, where
$e_i$ is the $i$-th standard basis vector, so nonzero $k$ places its value
$v_k$ at row $r_k$, column $c_k$. With $y = Ax$,
\[
  \partial L/\partial v_k \;=\; \bar y_{r_k}\, x_{c_k}:
\]
for every nonzero, one value is read from $\bar y$ at that entry's row index
and one from $x$ at its column index, and the two are multiplied. Vectorized,
that is two gathers (the indexed read $\code{out}[k] = v[\code{idx}[k]]$ over
all nnz entries at once, \code{grad\_y[rows]} in PyTorch) and one pointwise
multiply: about one matrix-vector product's worth of work, computed entirely
in PyTorch with no PETSc call, and with no reduction, since each nonzero's
gradient is independent. Duplicate coordinates are legal: PETSc sums them, and each
duplicate keeps its own gradient. For blocks the formula becomes the outer
product of two block gathers, $\partial L/\partial V_k = \bar y|_{R_k} \otimes\,
x|_{C_k}$, at the same cost. The input gradient $\bar x = A^{T}\bar y$ is
unchanged from \S\ref{sec:design}.

\paragraph{The update through a device pointer.} At the C level,
\code{MatSetValuesCOO} accepts a device pointer (\code{PetscGetMemType}
dispatches on the argument), but
petsc4py stages the values through a host array, so a CUDA parameter paid one
D2H copy per training step. JetSCI reports working around exactly this
limitation by calling the C function through \code{ctypes}~\cite{jetsci}. We
instead extended the binding in our fork: \code{setValuesCOO} accepts any
DLPack-capable object and passes its data pointer through.
Table~\ref{tab:upload} shows what this is worth on the A100: the device-path
update costs $1.6$--$2.7\times$ the product it precedes, so making the
operator trainable roughly triples the cost of a training step's forward
($2.6$--$3.7\times$); host staging costs a further $34$--$57\times$ over the
device path, and with it the value update dominates the step outright. The
update-to-product ratio is worse than on a sparser operator for a reason
worth noting: an SpMV here gets real reuse of $x$ (62 block neighbors per
row keep $x$ resident in L2), while the coordinate update is a pure scatter
over the value array with no reuse to find --- the denser the operator, the
worse the update looks beside its product.

The host route also has a memory behavior the timing column does not show:
each host-staged update passes through a device buffer the size of the
entire value array, freed only when the call retires, so updates issued
without synchronizing pile those buffers up. On the larger operator of
Table~\ref{tab:upload} the 109th unsynchronized upload exhausts the 40\,GB
card ($108 \times 362\,$MB $= 39.1\,$GB of staging buffers in flight,
against $39.2\,$GB free), while the device path allocates nothing per
call. Host staging is not merely
$34$--$57\times$ slower: at scale it makes device memory consumption depend
on how often the training loop synchronizes. (Its column in
Table~\ref{tab:upload} is therefore measured with a synchronize per call;
the measured synchronize cost of $19$--$26\,\mu$s adds under $2\%$ to it.)

\begin{table}[t]
\centering
\caption{Cost of adding a changed value set to the device \code{Mat}
($\mu$s), A100, double precision, against the product it accompanies. The
operators are the real assembled beam at two mesh sizes (12{,}168 and
249{,}900 unknowns); each mesh is one matrix read in two formats, so a row
pair differs only in format. ``device'' passes the CUDA tensor's pointer
through the extended binding; ``host'' stages the values through a host
array (one D2H copy, then PETSc's own staging back to the device); the
ratio is host over device.}
\label{tab:upload}
\begin{tabular}{lrrrrr}
\toprule
operator & values & \code{MatMult} & update (device) & update (host) & ratio \\
\midrule
cuSPARSE CSR, \texttt{12,6,6}         &   1{,}988{,}028 &   26.2 &   51.8 &   1922.7 & $37\times$ \\
BAIJCUDA, \texttt{12,6,6}             &   1{,}988{,}028 &   20.6 &   33.3 &   1878.5 & $56\times$ \\
cuSPARSE CSR, \texttt{34,17,17}       &  45{,}270{,}828 &  398.0 & 1070.4 &  36460.8 & $34\times$ \\
BAIJCUDA, \texttt{34,17,17}           &  45{,}270{,}828 &  309.0 &  667.6 &  36058.1 & $54\times$ \\
\bottomrule
\end{tabular}
\end{table}

\paragraph{Gates.} The trainable gates run on the real assembled beam ---
nothing smaller than 8{,}748 entries exists, because a $Q_2$ element couples
all 27 of its nodes, so \code{gradcheck} runs in its fast mode (the Jacobian
contracted against random vectors) rather than probing every value.
\code{gradcheck} passes in double precision on the GPU with
respect to the values alone and jointly with the input, for the cuSPARSE class
and for the block class on genuine $3\times3$ elasticity blocks; an analytic
gate checks
$\partial\|Ax\|^{2}/\partial v_k = 2\,(Ax)_{r_k} x_{c_k}$; a forward after a
value update bit-matches a freshly assembled matrix holding the same values;
and a training loop recovers the entries of the 108-unknown beam from 120
random $(x, Ax)$ pairs to under $5\%$ --- the recovery is linear
least-squares in the values however ill-conditioned $A$ is, but it needs at
least $8{,}748/108 = 81$ pairs before it is determined. The block path runs
the same gates on the host through the Kokkos block class, which shares its
block-coordinate machinery with the CUDA class. One asymmetry matters to
anyone training through the bridge: the value gradient is bitwise
reproducible run to run, while the input gradient inherits the
nondeterministic transposed product of \S\ref{sec:correctness} --- so the
joint \code{gradcheck} needs a nondeterminism tolerance and the value-only
gate needs none.

Three details cost time and are worth writing down. \code{gradcheck}'s
numerical probes perturb the parameter through \code{tensor.data}, which does
not advance the version counter the update-skip is keyed on; the gates pass a
fresh clone per call so that every probe reaches the matrix.
\code{MatSetPreallocationCOO} sorts its index arrays in place, so the copy of
the pattern kept for the backward gather must be taken before PETSc sees the
arrays; the resulting wrong-order gradient is invisible until a pattern with
unsorted or duplicate coordinates is tested. And the values are saved for
backward and re-added if another forward has moved the matrix on in between
(\code{gradcheck}'s probes do exactly this), so $A^{T}\bar y$ is always
evaluated against the matrix the graph was built with, and an in-place
mutation between forward and backward is rejected by PyTorch's own saved-tensor
version check.

\section{Batched right-hand sides}
\label{sec:batched}

A deep-learning workload rarely applies an operator to one vector: it applies
it to a batch. The batched path replaces $k$ products with one
\code{MatMatMult}, which on the device is a single cuSPARSE sparse-times-dense
multiply (SpMM) that reads the matrix once for the whole batch.

\paragraph{The layouts already agree.} The batch a PyTorch model naturally
produces is $X \in \mathbb{R}^{k\times n}$, batch dimension leading, stored
row-major. Read column-major, the same bytes are the $n\times k$ dense matrix
whose columns are the $k$ right-hand sides: exactly the operand
\code{MatMatMult} expects, in exactly the column-major order cuSPARSE prefers.
The natural deep-learning layout and the natural HPC layout are the same
memory, so the batch crosses the boundary the way vectors do, by pointer, with
no transpose anywhere in the path (\code{MatCreateDenseCUDA} on the device
pointer; a flat NumPy view on the host). The result $(k, m)$ is
PyTorch-allocated and wrapped the same way. By contrast,
\code{torch.sparse.mm} defines its dense operand as $(n, k)$ row-major, so
reaching the same vendor kernel from PyTorch's own sparse path involves a
transposed layout the model does not naturally hold.

\paragraph{A user-owned result matrix.} Unlike \code{MatMult},
\code{MatMatMult} produces a matrix, and normally creates it. PETSc's product
API has the one provision this path needs: when the result is dense, and only
then, the caller may create the correctly sized result itself and pass it with
\code{MAT\_REUSE\_MATRIX}, and the kernel writes into the caller's array in
place. The first product on a given result matrix runs the symbolic phase and
attaches product state to it, including the cuSPARSE SpMM workspace; later
products on the same object go straight to the numeric kernel, and a changed
\emph{input} matrix of the same type swaps in without repeating the symbolic
phase. This sharpens the lesson of \S\ref{sec:performance}: the cached wrapper
is no longer just a window onto a pointer, it carries solver state, and a cache
miss on the output buffer now costs a symbolic setup rather than a wrapper
construction. PyTorch's allocator recycles addresses tightly enough that the
same few-entry cache keeps a training loop on the numeric-only path.

\paragraph{Autograd and trainable values.} The backward pass is one call
to \code{MatTransposeMatMult}: $\bar X = (A^{T}\bar Y^{T})^{T}$, the same
transposed kernel as \S\ref{sec:design} applied to the batch. The value
gradient of \S\ref{sec:trainable} gains a sum over the batch,
\[
  \partial L/\partial v_k \;=\; \textstyle\sum_b \bar Y_{b,r_k}\, X_{b,c_k},
\]
two column gathers and a reduction over $b$: about one SpMM of work for the
whole batch, still computed entirely in PyTorch (the batched \emph{trainable}
path covers the scalar classes). The block class of \S\ref{sec:performance}
needs device dense-operand block products that upstream PETSc lacks; our
fork carries them, and the block comparison closes this section.

\paragraph{Gates.} The batched path carries 37 gates (19 host, 18 device),
mirroring \S\ref{sec:correctness}: \code{gradcheck} with respect to the batch,
the values, and both jointly; pointer identity of the dense window; the result
written into the pre-existing tensor; no device allocation in a 50-product
loop; a one-row batch bit-matching the vector path; and correctness on a
non-default stream. One nuance is worth writing down: \code{MatMult} and
\code{MatMatMult} accumulate a row in different orders, so the batched product
bit-matches a loop of \code{MatMult} calls only when the accumulation is
exact, as for the integer-valued Laplacians the bit-level gates use; for
random-valued operators the two kernels differ by an ulp and the gate is
$10^{-14}$ relative. The batched forward is bit-reproducible run to run, like
the forward of \S\ref{sec:correctness}.

\paragraph{Measurements.} Table~\ref{tab:spmm} times the batched product on
the block size 3 beam operator of Table~\ref{tab:main} read as scalar CSR
through the cuSPARSE class (980{,}100 unknowns, 181M nonzeros; the same
matrix as the block size 3 rows of Table~\ref{tab:spmmblock}, in a different
format), against the same product as $k$ bridged vector products, against
\code{MatMatMult} on PETSc-owned dense matrices, and against
\code{torch.sparse.mm}. Three observations. First, the looped path is flat
at the SpMV rate ($\approx 222\,$GF/s) while the batched path climbs to
$391\,$GF/s at $k=64$, the reuse of the matrix across the batch; one product
there is $1.76\times$ faster than the loop. Second, the bridge's cost over
raw PETSc is no longer the fixed per-call constant of
\S\ref{sec:performance}: it is $65\,\mu$s at $k=1$ but $1.4\,$ms ($21\%$
over raw) at $k=4$, settling to $\approx1.8\,$ms ($12\%$, then $3\%$) at
$k=16$ and $64$. The block path of Table~\ref{tab:spmmblock} shows no such
cost, so it is specific to the \code{aijcusparse} dense-result product, and
the likely mechanism is the caveat above: \code{apply\_mat} allocates a
fresh output tensor per call, and on an operator this dense a cache miss on
the result costs a symbolic setup that was noise on sparser operators.
Batching still amortizes the boundary, and a single right-hand side should
keep using the vector path. Third, \code{torch.sparse.mm} trails the
bridged path by $1.26$--$2.63\times$ up to $k=16$ but is $2.19\times$ faster
at $k=64$ ($27{,}143$ versus $59{,}388\,\mu$s), the mirror image of the
block-size crossover in
\S\ref{sec:performance}: which library wins depends on the shape, and the
bridge's job is to make the HPC kernel reachable at the shapes where it is the
faster one.

\begin{table}[t]
\centering
\caption{Time per batched product ($\mu$s) against the number of right-hand
sides $k$: the block size 3 beam operator read as scalar CSR through the
cuSPARSE class (980{,}100 unknowns), A100, double precision. Lower is
better. The looped path applies the bridged vector product $k$ times.}
\label{tab:spmm}
\begin{tabular}{lrrrr}
\toprule
& \multicolumn{4}{c}{right-hand sides $k$} \\
\cmidrule(l){2-5}
path & 1 & 4 & 16 & 64 \\
\midrule
bridge, one SpMM            &    1697.3 &    8027.8 &   16161.3 &   59387.7 \\
bridge, $k$ SpMVs           &    1632.4 &    6527.2 &   26115.9 &  104408.1 \\
PETSc alone (no PyTorch)    &    1632.5 &    6630.9 &   14390.0 &   57629.3 \\
\code{torch.sparse} CSR     &    2143.5 &   21125.9 &   23027.5 &   27143.4 \\
\bottomrule
\end{tabular}
\end{table}

\paragraph{Block operators.} On our fork the same batched path runs on the
block class of \S\ref{sec:performance} through native dense-operand block
kernels, and Table~\ref{tab:spmmblock} repeats the comparison on the beam
operator at block sizes 3 and 6. The batching win widens, and it grows with
block size: where the scalar product gains $1.76\times$ over its loop at
$k=64$, one block SpMM gains $3.13\times$ at block size 3 and $5.45\times$
at block size 6, because the batched kernel reuses the block structure
across the batch that the looped SpMV re-reads $k$ times, reaching
$1497\,$GF/s at block size 6, $k=16$. The bridge tracks PETSc called
directly within $0.3\%$ at every point --- the output-cache cost of
Table~\ref{tab:spmm} is absent from the native block path. Against
\code{torch.sparse} the picture is mixed. The bridge beats torch's own BSR
format nearly everywhere (by roughly $2\times$ at $k\geq16$; the one
exception is a $1.8\%$ loss at block size 6, $k=4$), but at block size 3,
$k=64$ it is $7\%$ slower than \code{torch.sparse} \emph{CSR} ($24{,}498$
versus $22{,}912\,\mu$s): torch's CSR kernel, not its block format, is its
strongest path on this operator, at the widest batch in this table as in
Table~\ref{tab:spmm}. Expanded to scalar CSR, torch beats its own block
format at $k=64$ at both block sizes, so a PyTorch user with a block
operator still chooses between discarding the block structure and paying
for keeping it, while the bridged path is the same one \code{MatMatMult}
call either way.

\begin{table}[t]
\centering
\caption{Time per batched product ($\mu$s) against $k$ for the beam operator
of Table~\ref{tab:main} at block sizes 3 and 6 (980{,}100 and 931{,}896
unknowns), A100, double precision. Lower is better. The block rows run the
fork's native block kernels; \code{torch.sparse} CSR is the same matrix
expanded to scalar CSR.}
\label{tab:spmmblock}
\begin{tabular}{lrrrr}
\toprule
& \multicolumn{4}{c}{right-hand sides $k$} \\
\cmidrule(l){2-5}
path & 1 & 4 & 16 & 64 \\
\midrule
\multicolumn{5}{l}{\emph{block size 3}} \\
bridge, one SpMM            &    1960.5 &    2435.4 &    5200.9 &   24497.5 \\
bridge, $k$ SpMVs           &    1199.6 &    4798.5 &   19191.2 &   76764.7 \\
PETSc alone (no PyTorch)    &    1961.8 &    2437.3 &    5187.8 &   24494.1 \\
\code{torch.sparse} BSR     &    4149.6 &    4650.2 &   11006.2 &   44353.9 \\
\code{torch.sparse} CSR     &    1676.9 &   15859.1 &   17399.0 &   22911.5 \\
\multicolumn{5}{l}{\emph{block size 6}} \\
bridge, one SpMM            &    2516.2 &    3483.4 &    7296.5 &   30691.7 \\
bridge, $k$ SpMVs           &    2618.9 &   10458.9 &   41864.2 &  167380.2 \\
PETSc alone (no PyTorch)    &    2515.7 &    3480.1 &    7290.5 &   30690.8 \\
\code{torch.sparse} BSR     &    3026.2 &    3422.4 &   14876.1 &   60001.0 \\
\code{torch.sparse} CSR     &    2980.8 &   30633.0 &   34687.6 &   43296.9 \\
\bottomrule
\end{tabular}
\end{table}

\section{Distributed operators}
\label{sec:mpi}

Everything above is one process and one GPU. This section distributes the
construction: the \code{Mat} is \code{MPIAIJCUSPARSE}, each MPI rank drives
one GPU, and the product's ghost exchange travels by GPU-aware MPI. The
reason to expect trouble is on record: JetSCI reports being unable to hold a
strict zero-copy path under MPI, needing one copy to translate its
globally-aware framework arrays into distributed PETSc
objects~\cite{jetsci}. Our setting is easier in one respect --- a PyTorch
rank holds exactly the local part of each vector, never a global array ---
and that is most of the difference: the per-rank wrap stays zero-copy
unchanged. What does not survive distribution is the wrapper \emph{cache} of
\S\ref{sec:performance}, because under MPI object creation is collective,
and repairing that is this section's story.

\begin{figure}[t]
\centering
\includegraphics[width=\textwidth]{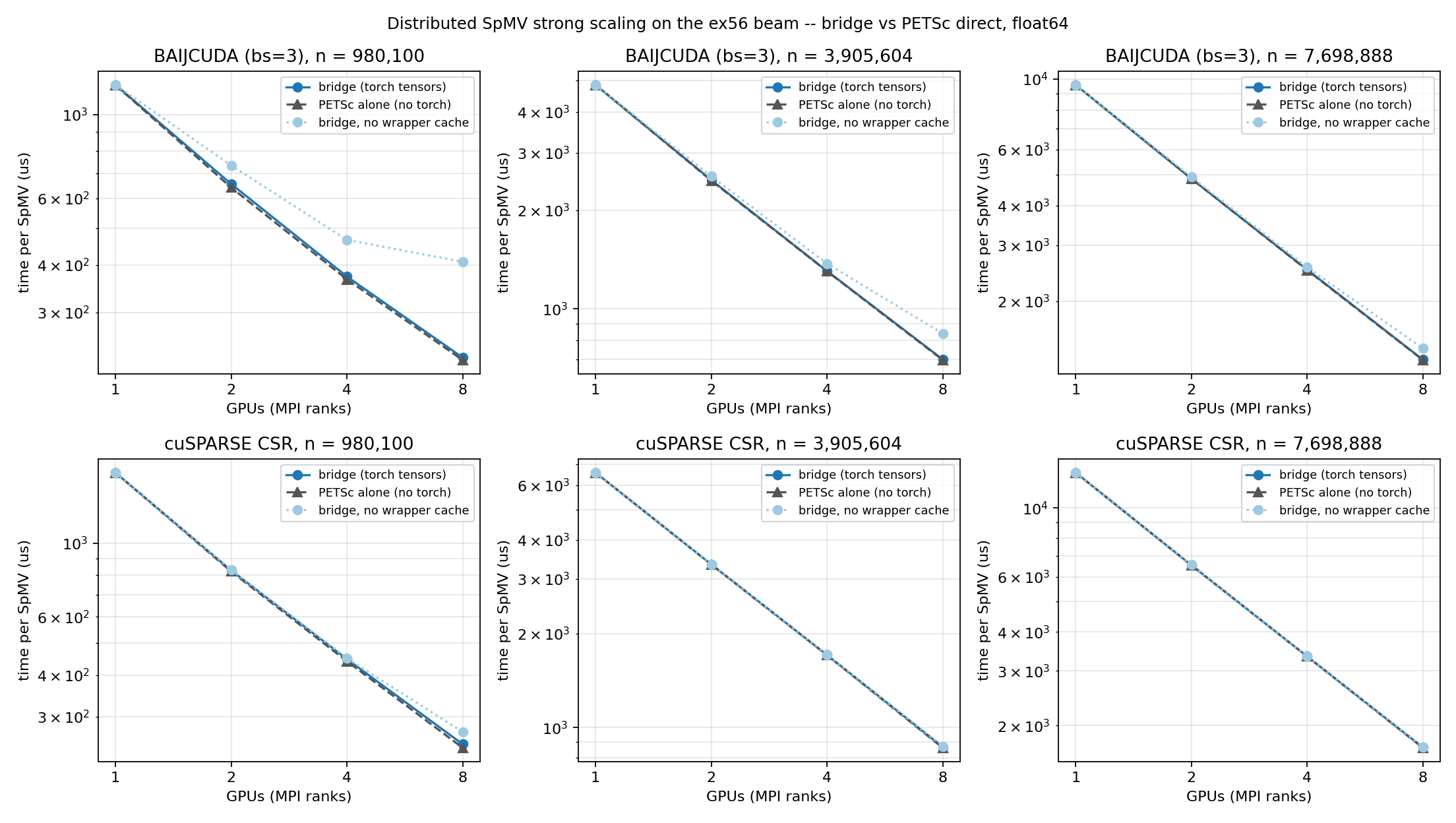}
\caption{Distributed strong scaling of the bridged product against PETSc
called directly (the data of Table~\ref{tab:mpi}); the top row is the
BAIJCUDA leg, the bottom row the cuSPARSE CSR leg, one panel per problem
size. The no-pool line pays a collective wrapper creation per product, a
fixed CPU cost that stands out exactly where strong scaling leaves the least
kernel to hide it under (the top-left panel); the pooled bridge tracks raw
PETSc everywhere.}
\label{fig:mpiscaling}
\end{figure}

\paragraph{Setup.} Measurements here are on Perlmutter: up to two nodes with
four A100-SXM4-40GB each --- the same node type as
\S\ref{sec:performance}--\S\ref{sec:batched}, deliberately, so that every
number in the paper comes from one machine --- one MPI rank per GPU,
GPU-aware cray-mpich over Slingshot-11, the same fork of PETSc (forked from
release 3.25.4) built with CUDA and MPI. The operator is the beam pattern of
\S\ref{sec:performance} at block size 3, distributed, at 980{,}100,
3{,}905{,}604 and 7{,}698{,}888 unknowns (181M, 733M and 1.45G nonzeros; the
top size sits at 68\% of the 32-bit \code{PetscInt} index ceiling, which is
what caps the ladder), and both legs of Table~\ref{tab:mpi} are the same
matrix in two formats. No file is read: the pattern is a structured $Q_2$
lattice, so each rank generates exactly its own contiguous block rows
directly, with no communication, gated by an exact check that the local
slices union to the serial pattern, entry for entry, at every rank count
used, and by an allreduced ownership-range check on every benchmark run.
Every point of Table~\ref{tab:mpi} and Figure~\ref{fig:mpiscaling} comes
from one job, so no table mixes node types --- and the node type matters
more than it might seem: the same sweep on 80\,GB A100s (HBM2e) runs
$11.5$--$18\%$ faster and \emph{not uniformly}, the block kernel gaining
most, which alone moves the one-GPU cuSPARSE/BAIJCUDA ratio at one million
unknowns from $1.361$ to $1.435$.

\paragraph{The per-rank wrap.} A distributed PETSc vector is one contiguous
device buffer per rank holding the locally owned entries, and a distributed
matrix acts on it block-row-wise. A rank's tensor of local length
$n_{\mathrm{loc}}$ therefore wraps by the same DLPack export as
\S\ref{sec:design} with the global size and the matrix's communicator
attached, \code{size=(n\_loc, N)}. Pointer identity holds per rank in both
directions, and the bridged forward bit-matches a pure-PETSc distributed
\code{MatMult}, ghost exchange included, at every rank count measured. The
stream argument of \S\ref{sec:streams} carries over: the event handshake
brackets the whole product, communication included, and the
non-default-stream gate passes at every rank count.

\paragraph{Creation is collective: every rank must create together.}
The cache of \S\ref{sec:performance} keyed wrappers on buffer addresses and
created a wrapper on a miss. Under MPI creation of a distributed \code{Vec}
is collective (\code{PetscLayoutSetUp} performs an \code{MPI\_Allgather}),
and each rank hits or misses its cache independently (one rank's
allocator recycles an address on a step where another's does not), so
per-rank cache decisions leave some ranks inside a collective creation their
peers never enter. Our first correct fix allreduced the cache decision on
every product; the bridge then trailed raw PETSc by $49\,\mu$s per product
with mpi4py's generic allreduce, which serializes ("pickles") Python
objects, and $18\,\mu$s after moving to its fixed-size buffer allreduce
(four GPUs, measured during development on a four-million-unknown five-point
Laplacian; the cost is a property of the boundary, not of the operator).

The tempting repair is to make creation itself communication-free --- the
vector layout is replicated state, so a new wrapper could reference a
template's layout and skip the Allgather --- and it is wrong for a reason
worth writing down. PETSc's debug builds run an \code{MPI\_Barrier} inside
every object creation (\code{PetscCommDuplicate}) precisely to trap
creation that is not aligned across ranks, and that check is required: every creation also draws
an MPI tag from a counter shared by the communicator's objects, so if the
ranks disagree on how many objects they have created, the tags of every
object created collectively afterwards desynchronize, and some later
exchange pairs sends with the wrong receives. Every rank must enter every
PETSc object creation, together, no matter how the layout is obtained. The
correct design creates one pooled
wrapper \code{Vec} per operand role, at deterministic points every rank
reaches together, and on each product swaps the device pointer locally
(\code{VecCUDAPlaceArray}, exposed in our fork as
\code{Vec.placeWithDLPack}) --- and only on ranks whose buffer address
actually changed. The pointer swap is purely local, so the per-product
allreduce disappears. Two gates hold this honest: a swap performed on rank 0
alone followed by a barrier, which hangs if the swap communicates, and forty
products under rank-dependent allocator churn, which deadlocks if any
per-rank path creates.

\paragraph{Measurements.} With pooled wrappers the bridge tracks raw PETSc
at every point measured (Table~\ref{tab:mpi}, Figure~\ref{fig:mpiscaling}):
over all 24 configurations (two formats, three sizes, one to eight GPUs)
the bridge-vs-raw gap is a fixed few microseconds, $-1.6$ to
$+14.1\,\mu$s, that does not grow with rank count. At the top point, 7.7M
unknowns on eight GPUs across two nodes, the gap is $+3.1\,\mu$s on the
block leg ($1310.9$ versus $1307.8\,\mu$s) and $+4.5$ on the CSR leg,
parallel efficiency $0.91$ and $0.95$ for the bridge against $0.92$ and
$0.96$ raw, about $2.2\,$TF/s on the block leg --- and holding per-rank work
fixed, 3.9M unknowns on two GPUs and 7.7M on four take the same time
($3343.3$ versus $3338.0\,\mu$s). The one-GPU column is itself a
cross-check: it reproduces the block size 3 column of Table~\ref{tab:main}
to $0.04\%$ from a different script and a different construction path.

The \code{no wrapper pool} row is the fallback that creates wrappers
collectively on every product, and its cost is the small-end lesson of
\S\ref{sec:performance} with rank count rather than problem size shrinking
the kernel: per-call creation is a fixed CPU cost, so it hides under a long
kernel and stands out as strong scaling makes the kernel short. At the
cheapest point measured (one million unknowns on eight GPUs, block leg, a
$228\,\mu$s kernel) the fallback runs $1.79\times$ slower than the pooled
bridge ($407.9$ versus $227.7\,\mu$s), and the ratio falls monotonically
toward one as the kernel lengthens ($1.00$ at 7.7M unknowns on the CSR
leg).

One result appears only at rank counts above one: the block advantage
erodes under strong scaling. The same-matrix cuSPARSE/BAIJCUDA ratio at one
million unknowns falls from $1.361$ on one GPU to $1.263$, $1.200$ and
$1.090$ on two, four and eight ($1.355 \to 1.298$ at 7.7M). The halo
exchange is format-independent, and the block kernel, being the faster one,
has less compute to hide it behind --- so it scales worse ($0.66$ against
$0.82$ efficiency at one million unknowns on eight GPUs) while remaining
faster in absolute terms at every point. A block-versus-CSR ratio quoted
without its GPU count is incomplete.

\begin{table}[t]
\centering
\caption{Distributed SpMV: time per product ($\mu$s) for the same generated
beam operator in two formats, double precision, Perlmutter A100-SXM4-40GB,
one rank per GPU; up to 4 ranks is one node, 8 ranks is two nodes of four
GPUs each. The three sizes carry 181M, 733M and 1.45G nonzeros. \code{no
wrapper pool} creates wrapper \code{Vec}s collectively on every product (the
fallback when the fork's pointer swap is unavailable). The diagonal 3.9M at
2 ranks $\to$ 7.7M at 4 ranks holds per-rank work fixed.}
\label{tab:mpi}
\begin{tabular}{lrrrr}
\toprule
& \multicolumn{4}{c}{ranks (GPUs)} \\
\cmidrule(l){2-5}
path & 1 & 2 & 4 & 8 \\
\midrule
\multicolumn{5}{l}{\emph{BAIJCUDA}} \\
\multicolumn{5}{l}{\quad $980{,}100$ unknowns} \\
\quad bridge (torch tensors)      &   1198.4 &    655.3 &    373.0 &    227.7 \\
\quad PETSc alone (no PyTorch)    &   1197.3 &    641.3 &    366.7 &    224.4 \\
\quad bridge, no wrapper pool     &   1198.1 &    733.8 &    466.5 &    407.9 \\
\multicolumn{5}{l}{\quad $3{,}905{,}604$ unknowns} \\
\quad bridge (torch tensors)      &   4840.8 &   2474.9 &   1304.6 &    699.9 \\
\quad PETSc alone (no PyTorch)    &   4841.0 &   2466.6 &   1302.1 &    697.0 \\
\quad bridge, no wrapper pool     &   4840.7 &   2539.8 &   1374.5 &    839.9 \\
\multicolumn{5}{l}{\quad $7{,}698{,}888$ unknowns} \\
\quad bridge (torch tensors)      &   9593.0 &   4861.3 &   2516.4 &   1310.9 \\
\quad PETSc alone (no PyTorch)    &   9590.4 &   4862.9 &   2508.3 &   1307.8 \\
\quad bridge, no wrapper pool     &   9594.0 &   4927.4 &   2560.7 &   1422.7 \\
\multicolumn{5}{l}{\emph{cuSPARSE CSR}} \\
\multicolumn{5}{l}{\quad $980{,}100$ unknowns} \\
\quad bridge (torch tensors)      &   1631.4 &    827.8 &    447.6 &    248.1 \\
\quad PETSc alone (no PyTorch)    &   1631.9 &    822.3 &    441.2 &    242.0 \\
\quad bridge, no wrapper pool     &   1631.4 &    831.0 &    450.3 &    270.2 \\
\multicolumn{5}{l}{\quad $3{,}905{,}604$ unknowns} \\
\quad bridge (torch tensors)      &   6593.2 &   3343.3 &   1710.4 &    865.8 \\
\quad PETSc alone (no PyTorch)    &   6592.3 &   3340.4 &   1708.0 &    860.7 \\
\quad bridge, no wrapper pool     &   6593.7 &   3347.3 &   1714.4 &    870.7 \\
\multicolumn{5}{l}{\quad $7{,}698{,}888$ unknowns} \\
\quad bridge (torch tensors)      &  12995.0 &   6551.2 &   3338.0 &   1702.0 \\
\quad PETSc alone (no PyTorch)    &  12990.7 &   6546.7 &   3334.4 &   1697.4 \\
\quad bridge, no wrapper pool     &  12992.2 &   6568.5 &   3340.3 &   1708.9 \\
\bottomrule
\end{tabular}
\end{table}

\paragraph{Batched products distribute.} The batched path of
\S\ref{sec:batched} extends by the same two moves: the local block of a
distributed $(n, k)$ dense operand is an $(n_{\mathrm{loc}}, k)$
column-major array, which is again a rank's $(k, n_{\mathrm{loc}})$
row-major torch batch, wrapped per rank and held in a pool keyed
additionally on $k$ and the product direction, repointed by the dense
analogue of the pointer swap (\code{MatDenseCUDAPlaceArray}). Where a
kernel stages a dense operand through a host mirror, the bridge must also
keep PETSc's offload tracking coherent with torch's direct use of the
placed device buffers: mark the input's device array authoritative before
the product, pull the result back after (both purely local; no-ops when
the kernel is device-resident).

\paragraph{A measured limitation, then its fix.} As first measured, the
distributed batched path was correct but slow: PETSc's MPI
sparse-times-dense kernels were \emph{host} kernels (the row scatter
sent from a host mirror, the off-diagonal update run on the host), so
even \emph{raw} PETSc's SpMM lost an order of magnitude to $k$ looped
SpMVs. Two fixes close the gap, one on each side of the boundary. On the
PETSc side (our fork; an upstream submission is planned) the forward
product is now device-resident: a \code{PetscSF} ghost gather between
device buffers feeds cuSPARSE SpMM with $\beta = 1$ for the off-diagonal
add, and the gather and kernel state persist across
\code{MAT\_REUSE\_MATRIX} applies --- raw SpMM went from $14$--$17$ to
$421$--$508$\,GF/s on two ranks, measured on the five-point Laplacian the
fix was developed against. The fast kernel then exposed a
pre-existing flaw on the bridge side that the slow kernel had masked:
PETSc treats a user-created dense result that never went through
\code{MAT\_INITIAL\_MATRIX} as disposable and tears its product state down
after every numeric, so the bridge was silently paying a full symbolic
(SF construction, work-buffer and descriptor churn) per apply --- about a
hundred symbolic setups per hundred applies in the event log. The pooled
result wrapper is therefore \emph{primed} once with a persistent product
(\code{MatProductCreateWithMat} plus the symbolic phase, exposed in the
fork binding), after which an apply is an operand refresh plus the numeric
kernel. On the beam the fix holds: the full sweep's log shows two symbolic
setups against 547 numeric kernels, and bridged SpMM tracks raw PETSc
within $1.1\%$ at every distributed point ($1.000$--$1.011$ across two and
four GPUs at both sizes), gains $1.6$--$1.9\times$ over $k$ looped bridged
SpMVs, and reaches $1535\,$GF/s at four GPUs ($k=64$, 3.9M unknowns). The
residual bridge cost appears only at one GPU ($1.8$--$8\%$, worst at
$k=16$) --- the same \code{aijcusparse}-specific output cost as
Table~\ref{tab:spmm}, absent from every distributed point and from the
block leg below entirely.
The scalar transpose product still runs the host kernel, and small batches
at higher rank counts remain exchange-latency-bound --- kernel properties
the bridge now mirrors rather than multiplies.

The block classes distribute the same way on the fork: the forward product
is the native block SpMM of Table~\ref{tab:spmmblock} behind the same SF
shape, the transpose direction reuses that SF reversed
(\code{PetscSFReduce}) rather than waiting on a separate kernel, and the
pooled, primed machinery of this section carries over unchanged. Bridged
block SpMM tracks raw PETSc within $0.4\%$ at every point
($0.998$--$1.004$), gains $3.0$--$3.9\times$ over $k$ looped block SpMVs
--- batching the block format buys about twice what batching the scalar
format does --- and reaches $4189\,$GF/s at four GPUs ($k=16$, 3.9M
unknowns), $2.5\times$ the scalar leg at the matching point ($24.3$ versus
$61.1\,$ms at $k=64$). An earlier draft
reported the loop baseline at two ranks only, because at three or more
each looped apply stalled about $13$--$18\,$ms. This benchmark localized
the stall, and it was not the exchange: profiling showed the fork's
merge-path block-SpMV kernel serializing a row walk across the halo
operator's empty block rows on interior ranks. With that walk replaced by
a binary search the stall is gone (on the operator here the looped
block apply at four GPUs matches the SpMV benchmark of
Table~\ref{tab:mpi} to $0.4\%$), with bitwise-identical results: the
bridge inherits its kernels' properties, good and bad, and here the
benchmark paid for itself by exposing one.

\paragraph{Trainable values extend to MPI with one addition.} The upload path
of \S\ref{sec:trainable} was already collective and carries over unchanged
(the DLPack extension of \code{setValuesCOO} is class-agnostic, so the
distributed CUDA class takes the device pointer with no further binding
work), with each rank supplying the coordinates of its locally owned rows. The
addition is in the gradient: $\bar v_k = \bar y_{r_k} x_{c_k}$ reads $x$ at
global column indices, and some of those columns live on other ranks. At
construction the operator collects the off-rank columns its pattern touches
and builds one \code{VecScatter} into a torch-owned ghost buffer wrapped
once with DLPack; each backward runs the scatter (backward is already
collective) and evaluates the gather-multiply of \S\ref{sec:trainable} in
PyTorch over the concatenation of local and ghost entries. Two facts keep
the distributed design as small as it looks. Per-rank backward of the local
loss already is the global-loss value gradient, with no reduction: a locally
owned value feeds only locally owned rows. And skipping the upload of an
unchanged parameter, a per-rank decision, cannot deadlock, because
with local-row coordinates the \code{PetscSF} inside \code{MatSetValuesCOO}
has no remote leaves, so the collective exchanges no messages and an
unpaired skip strands no one.

\paragraph{Gates.} The distributed path carries 61 host and 60 device gates
across four suites (apply, batched, trainable, and block trainable: 13,
23, 13 and 12 host; 18, 23, 9 and 10 device) at one to three ranks on
the host and one, two and four ranks on the device; the two-node campaign
additionally ran the apply, batched and trainable device suites at eight
ranks. \code{gradcheck} cannot run
under MPI (its probes are not collective), so the autograd gates become
collective directional derivatives: a central difference of the allreduced
loss against the allreduced analytic derivative, in the input and in the
values. Beyond the ports of earlier gates (per-rank pointer identity,
bit-match against the distributed kernel, device-resident ghost gather),
the distributed suites gate the machinery of this section itself: that the
pool swap does not communicate, that rank-dependent allocator churn cannot
deadlock, that GPU-aware MPI is actually active in the environment, and
that the primed forward product coexists with interleaved transpose
applies --- on a square operator the two directions' result shapes
coincide, which is why the pools are keyed by direction.
Assertions are themselves allreduced so that every rank fails together ---
a convention whose value the two-node campaign demonstrated by violating it
once: a test matrix's preallocation bound broke for ranks owning fewer rows
than a grid line, six of eight ranks stopped with the error while the other
two entered a collective assembly, and any rank-asymmetric failure ahead of
a collective is a deadlock, not an error report.

\section{Limitations and outlook}

The bridge is a real-double construction. The trainable path moves values
only: the sparsity pattern is fixed at construction, so it learns an operator
with a prescribed stencil, not the stencil itself; and its block classes are
extensions carried in our fork, as are the petsc4py binding changes of
\S\ref{sec:trainable} and the pointer-swap methods of \S\ref{sec:mpi}. The
batched path covers the scalar AIJ classes and the block classes, sequential
and distributed, the device block products in both directions being kernels
carried in our fork; under MPI the scalar transpose direction still waits on
a device-resident kernel (the forward product has one in our fork,
\S\ref{sec:mpi}). The batched trainable gradient is not implemented on a
distributed operator (the construction stops with an explicit error rather
than falling back), the Kokkos classes are tested only in a host execution
space, and two
nodes is the measured depth. Complex scalars
follow PETSc's build-time scalar type and are untested here.

More generally, the exercise suggests that the interesting cost in coupling a
sparse HPC library to a tensor framework is not data movement, a problem
DLPack has solved, but per-call object construction and destruction at the boundary. A
sparse operator applied once per training step at a million unknowns can absorb a
hundred microseconds of Python; the same operator applied inside a Krylov solve
at ten thousand unknowns cannot. Any bridge of this kind should be measured at
the small end, where framework overhead is visible, rather than at the large end,
where the kernel hides it.

Nothing here differentiates through a solve: gradients reach the vectors an
operator acts on and, in \S\ref{sec:trainable}, its stored nonzeros, but a
solve $x = A^{-1}b$ enters the graph only if its iteration is unrolled. That
is the natural sequel. The backward pass of a solve is a transpose solve with
the same operator, $\bar{b} = A^{-T}\bar{x}$, an operation PETSc provides
(\code{KSPSolveTranspose}); the gradient with respect to the operator's
nonzeros is the outer product $-\bar{b}\,x^{T}$ restricted to the sparsity
pattern, which is the trainable path of \S\ref{sec:trainable} placed behind
an implicit solve. The pieces exist separately today:
\code{torch-sla}~\cite{torchsla} runs adjoint solves behind
\code{torch.autograd.Function} but does not yet wrap the distributed,
preconditioned backends it names, and PETSc's discrete adjoint time
integrators (\code{TSAdjoint})~\cite{tsadjoint} have been driven from PyTorch once, for neural
ODEs whose right-hand side is a dense network~\cite{pnode}. Their
combination --- distributed, preconditioned, implicit solves whose gradients
flow into the values of a sparse operator --- does not yet exist, and the
per-call boundary economics measured here, with the pooling and pointer-swap
machinery they force, are the part of such a construction this paper
supplies.

Nothing here generates device code either: the operator dispatches to kernels
compiled when PETSc was built, and a kernel PETSc lacks must be hand-written,
as the device dense-operand block products above were for our
fork. Generating a sparse kernel from a format description, the
problem TACO~\cite{taco} posed for tensor algebra and the MLIR sparse tensor
dialect~\cite{mlirsparse} carries into a production compiler stack, is the
scoped form of that gap: not a compiler in the bridge, but a generator for
the kernels a bridge exposes as missing.

\section*{Availability}

The code (the bridge library, its correctness gates, and the benchmark
scripts, under a BSD-2-Clause license), the measurement data behind every
table, and this paper's source are published together at
\url{https://gitlab.com/markadams4/petsc-claude-papers}, in the
\code{petsc-pytorch-bridge/} directory (\code{code/}, \code{data/}, and
\code{paper/} respectively); the annotated tag
\code{petsc-pytorch-bridge-v1} marks the state this version's numbers come
from. The beam operator is produced by stock PETSc:

\begin{lstlisting}[language={}]
./ex56 -dm_plex_dim 3 -dm_plex_simplex 0 \
  -dm_plex_box_lower 0,-0.5,-0.5 -dm_plex_box_upper 10,0.5,0.5 \
  -dm_plex_box_faces 54,27,27 -petscspace_degree 2 -run_type 4 -lx 10 \
  -max_conv_its 1 -snes_max_it 1 -snes_type ksponly -n_solves 1 \
  -ksp_type preonly -pc_type none -dm_mat_type baij \
  -dm_reorder_section -dm_reorder_section_type rcm \
  -ksp_view_mat binary:beam.dat
\end{lstlisting}

\noindent
(in \code{src/snes/tutorials}; vary \code{-dm\_plex\_box\_faces} for the
other meshes). The benchmarks do not read that dump: they generate
instances of the beam's block pattern directly
(\code{beam\_block\_pattern} in \code{code/petsc\_torch\_bridge/matrices.py}),
checked entry for entry against assembled \code{ex56} operators at two
component counts by the committed gates. Only the real-valued operators
(the anchors of \S\ref{sec:performance} and every matrix that carries a
gradient) come
from \code{ex56} itself, via \code{dump-ex56-operators.sh} in
\code{code/scripts/}; the
small ones are committed under \code{code/tests/data/}. The fork carries device
twins of the example (\code{ex56cu}, \code{ex56k}) that assemble the same
operator on the GPU; nothing in the operator pipeline needs them --- every
operator here is reproducible from the host example alone. The PETSc
configure line used here is in \code{code/scripts/}; the fork carrying the
BAIJCUDA block classes and the binding extensions will be published the same
way, tagged and archived with a DOI, for the final version of this paper.
Under \code{code/benchmarks/}, Figure~\ref{fig:bench} and
Table~\ref{tab:main} are reproduced by \code{bench\_spmv.py},
Table~\ref{tab:upload} by \code{bench\_upload.py},
Tables~\ref{tab:spmm} and~\ref{tab:spmmblock} by \code{bench\_spmm.py}, and
Table~\ref{tab:mpi} and Figure~\ref{fig:mpiscaling} by
\code{bench\_spmv\_mpi.py} under \code{srun} (the batched counterpart is
\code{bench\_spmm\_mpi.py}); \code{scripts/emit-paper-tables.py} regenerates
every table body in this paper from the measurement CSVs in \code{data/} and
verifies the text against them.

\section*{Use of AI}

Substantial portions of this work were produced by Anthropic's Claude
models, operating agentically through Claude Code under the author's
direction. The AI contributions to this paper include the bridge
implementation and its petsc4py binding extensions; the pooled-wrapper and
primed-product designs of \S\ref{sec:performance} and \S\ref{sec:mpi} and
the boundary-cost measurements that motivate them; the beam-pattern
generator and the exact structural gates that validate it against assembled
\code{ex56} operators; the correctness-gate suites; the measurement
campaigns and data reduction; proposing several of the lines of development
pursued, and abandoned, here; and drafting of the manuscript. The author
conceived and directed the research program, set and pruned the lines of
investigation, made all design and experimental decisions, and was the
final editor. All AI-produced results were gated on bitwise or
tolerance-based numerical checks and exact structural checks, every number
reported here comes from executing the code on the hardware described in
\S\ref{sec:performance}, every table is generated from the committed
measurement data by a script that also verifies the text against it, and
the reported numbers come from a single tagged source tree; the author
takes full responsibility for the content.

\section*{Acknowledgements}

This material is based upon work supported by the U.S. Department of Energy,
Office of Science, Office of Advanced Scientific Computing Research, Scientific
Discovery through Advanced Computing (SciDAC) Program through the FASTMath
Institute, under contract number DE-AC02-05CH11231 at Lawrence Berkeley National
Laboratory.

\end{document}